\pdfoutput=1
\documentclass[11pt,a4paper]{article}

\usepackage[utf8]{inputenc}
\usepackage[T1]{fontenc}
\usepackage{lmodern}
\usepackage[margin=2.5cm]{geometry}
\usepackage{amsmath,amssymb,amsthm}
\usepackage{booktabs}
\usepackage{graphicx}
\usepackage{multirow}
\usepackage{algorithm}
\usepackage{algpseudocode}
\usepackage{microtype}
\usepackage[hidelinks]{hyperref}
\usepackage{url}

\newcommand{\acnl}{\overline{\mathrm{NL}}_{\mathrm{c}}}
\newcommand{\NL}{\mathrm{NL}}
\newcommand{\F}{\mathbb{F}_2}
\theoremstyle{definition}
\newtheorem{definition}{Definition}

\title{Optimizing the Average Coordinate Nonlinearity of $8\times 8$ S-boxes with a Coordinate Walsh--Hadamard Spectrum Cost Function}
\author{Ismel Mart\'{i}nez-D\'{i}az\\[2pt]
\small Department of Mathematics, University of Lleida, Jaume II 69, 25001 Lleida, Spain\\
\small \texttt{imd6@alumnes.udl.cat}}
\date{December 2026}

\begin{document}
\maketitle

\begin{abstract}
The average nonlinearity of the eight coordinate Boolean functions is the nonlinearity measure most often reported for $8\times 8$ substitution boxes (S-boxes) designed for image encryption. The usual target is 112, the value of the Advanced Encryption Standard (AES) S-box. This value is a benchmark, not a ceiling: balanced Boolean functions in eight variables reach 116. The measure covers only 8 of the 255 nonzero component functions, so it is secondary to the overall nonlinearity $\NL(S)$ and must be reported together with it. This work studies how far a Walsh--Hadamard spectrum (WHS) cost restricted to the coordinate functions raises the average coordinate nonlinearity, and how this affects $\NL(S)$ and the differential uniformity (DU). In 100 seeded runs from random permutations with 20{,}000 cost evaluations, a deterministic hill climbing with this cost reached 112 in 95 runs, and in all 100 without its no-improvement stop or with simulated annealing. With the same budget, the usual WHS cost over all 255 components never exceeded 107.25. With the coordinate cost, $\NL(S)$ stays at the level of a random permutation (92.8 on average) and DU at about 11 on average; a second pass with the full cost that keeps every coordinate at 112 raises $\NL(S)$ to 96.90 on average. A second method constructs the S-box coordinate by coordinate, bijective by construction, and goes beyond the benchmark: it reaches an average of 115.31 over 100 runs. A comparison with 17 published S-boxes, all recomputed from transcriptions checked against the source articles, places these S-boxes among chaos- and optimization-based designs, and below algebraic constructions in $\NL(S)$ and DU. The first method is available in the Ceibaco web platform.
\end{abstract}


\section{Introduction}\label{sec:intro}

Substitution boxes (S-boxes) are the main nonlinear component of block ciphers, and they are also a central component of many image encryption schemes. There, $8\times 8$ S-boxes are generated from chaotic maps, from algebraic structures such as finite fields, elliptic curves or group actions, or by heuristic search. Since the works of Tang et al.~\cite{tang2005} and Chen et al.~\cite{chen2004}, these S-boxes are usually evaluated by the nonlinearity of their eight coordinate Boolean functions, reported individually and as their average, together with the strict avalanche criterion (SAC), the bit independence criterion (BIC), and the maximum differential and linear probabilities.

The average coordinate nonlinearity $\acnl(S)$ is a secondary measure. Resistance to linear cryptanalysis is determined by the overall nonlinearity $\NL(S)$, the minimum nonlinearity over all 255 nonzero component functions $v\cdot S$, of which the coordinate functions are only 8. An S-box can therefore have a high $\acnl(S)$ and a much lower $\NL(S)$, as Dimitrov~\cite{dimitrov2020} showed for several chaos-based designs. In the image encryption literature the common target for $\acnl(S)$ is 112, the value of the AES S-box~\cite{daemen1999}, all of whose 255 components have nonlinearity 112. This value is a benchmark, not an upper bound: balanced Boolean functions in eight variables reach nonlinearity 116, and S-boxes with $\acnl(S)=114.5$~\cite{dimitrov2020} and $\acnl(S)=116$~\cite{duong2025} have been constructed.

Cost functions based on the Walsh--Hadamard spectrum (WHS), introduced by Clark and Jacob~\cite{clark2000,clark2004} for Boolean functions and developed for S-boxes by Kuznetsov et al.~\cite{kuznetsov2021,kuznetsov2024,kuznetsov2024sbgen}, guide local searches towards high nonlinearity by penalizing all large Walsh coefficients, not only the largest one. For S-boxes, these cost functions are applied to all 255 component functions and target $\NL(S)$. This work studies the restriction of the same cost to the 8 coordinate functions. It asks how far the restricted cost raises $\acnl(S)$, how this affects $\NL(S)$ and the differential uniformity, and how it compares with other searches and cost functions under the same evaluation budget. The contributions are the following.
\begin{itemize}
\item A coordinate WHS cost, which is the cost of Kuznetsov et al.~\cite{kuznetsov2024} restricted to the coordinate functions, used within a deterministic hill climbing over swaps of S-box entries (Algorithm~\ref{alg:hc}). In 100 seeded runs from random permutations it reaches $\acnl(S)=112$, with all eight coordinates at 112, in 95 runs within 20{,}000 cost evaluations, and in all 100 without the no-improvement stop. Its $\NL(S)$ and DU remain those of a random permutation.
\item A controlled comparison from the same initial S-boxes and with the same budget. It covers the full WHS cost with hill climbing and simulated annealing (the search strategy of SBGen~\cite{kuznetsov2024sbgen}), simulated annealing and restarts with the coordinate cost, a combined cost, a two-phase search that raises $\NL(S)$ while keeping every coordinate at 112, and a sweep of the cost parameters $R$ and $X$.
\item A coordinate-by-coordinate construction (Algorithm~\ref{alg:cbc}) that is bijective by construction and exceeds the benchmark: an average $\acnl(S)$ of 115.31 over 100 runs.
\item A comparison with 17 S-boxes from 14 published works, all recomputed with one implementation from transcriptions validated against the source articles.
\end{itemize}
The first method is available in the Ceibaco web platform~\cite{martinez2023}. Section~\ref{sec:ceibaco} describes its configuration there and an image encryption demonstration with control S-boxes.

The paper is organized as follows. Section~\ref{sec:prelim} gives the definitions and bounds. Section~\ref{sec:methods} describes the cost function, the two methods and the experimental protocol. Section~\ref{sec:results} reports the results, Section~\ref{sec:ceibaco} the availability in Ceibaco and the image encryption demonstration, Section~\ref{sec:discussion} the limitations, and Section~\ref{sec:conclusion} concludes.

\section{Preliminaries}\label{sec:prelim}

\subsection{Nonlinearity measures and bounds}

For a Boolean function $f:\F^n\to\F$, the Walsh--Hadamard transform is
\begin{equation}\label{eq:wht}
W_f(\omega)=\sum_{x\in\F^n}(-1)^{f(x)\oplus\omega\cdot x},\qquad \omega\in\F^n,
\end{equation}
and the nonlinearity of $f$, its Hamming distance to the set of affine functions, is
\begin{equation}\label{eq:nl}
\NL(f)=2^{n-1}-\tfrac12\max_{\omega\in\F^n}|W_f(\omega)|.
\end{equation}
For an $n\times n$ S-box $S$, the component functions are $v\cdot S$ for $v\in\F^n\setminus\{0\}$, and the coordinate functions $f_0,\dots,f_{n-1}$ are the components with $v$ of Hamming weight one; $f_0$ is the most significant output bit. The overall nonlinearity and the average coordinate nonlinearity are
\begin{equation}\label{eq:nls}
\NL(S)=\min_{v\neq 0}\NL(v\cdot S),\qquad \acnl(S)=\frac1n\sum_{i=0}^{n-1}\NL(f_i).
\end{equation}
The differential uniformity is $\delta(S)=\max_{a\neq 0,b}|\{x: S(x\oplus a)\oplus S(x)=b\}|$; the maximum differential probability is $DP=\delta(S)/2^n$, and the maximum linear probability is $LP=\max_{v\neq0,\omega\neq 0}|W_{v\cdot S}(\omega)|/2^{n+1}$.

For $n=8$, the nonlinearity of any Boolean function is at most $2^7-2^3=120$, attained only by bent functions, which are not balanced. Every coordinate function of a bijective S-box is balanced. For a balanced function in 8 variables every Walsh coefficient is a multiple of 4 and $\max_\omega|W_f(\omega)|>16$, so $\max_\omega|W_f(\omega)|\ge 20$ and $\NL(f)\le 118$. The highest nonlinearity known for balanced functions in 8 variables is 116. The best known $\NL(S)$ for bijective $8\times 8$ S-boxes is 112, attained by the AES S-box, which also has $\delta(S)=4$. Since the coordinate functions are components, $\NL(S)\le\min_i\NL(f_i)\le\acnl(S)$.

\subsection{WHS cost functions}

Clark and Jacob~\cite{clark2000} introduced, for Boolean functions, the cost
\begin{equation}\label{eq:whs}
C_{R,X}(f)=\sum_{\omega\in\F^n}\bigl||W_f(\omega)|-X\bigr|^R,
\end{equation}
studied further by Clark et al.~\cite{clark2004} and used in heuristic designs of balanced Boolean functions~\cite{millan1998}. Kuznetsov et al.~\cite{kuznetsov2021,kuznetsov2024} applied it to S-boxes by summing it over all 255 component functions, and found $R=12$, $X=0$ to be a good choice for $\NL(S)$. With $X=0$ and a large $R$, the cost is dominated by the largest coefficients but, unlike $\max_\omega|W_f(\omega)|$, it also decreases when other large coefficients decrease, which gives a local search a more informative landscape. Other cost functions for S-boxes have been proposed by Picek et al.~\cite{picek2016cost} and by Kuznetsov et al.~\cite{kuznetsov2022,kuznetsov2024crypto,kuznetsov2024electronics}.

\section{Methods}\label{sec:methods}

\subsection{Coordinate WHS cost}

\begin{definition}[Coordinate WHS cost]
For an $8\times 8$ S-box $S$ with coordinate functions $f_0,\dots,f_7$,
\begin{equation}\label{eq:coord}
C_{\mathrm{coord}}(S)=\sum_{i=0}^{7}\sum_{\omega\in\F^8}\mathbf 1_{|W_{f_i}(\omega)|>X}\left(\frac{|W_{f_i}(\omega)|-X}{4}\right)^R,\qquad R=12,\ X=0.
\end{equation}
\end{definition}
The full WHS cost $C_{\mathrm{full}}(S)$ is the same sum taken over all 255 components $v\cdot S$ instead of the 8 coordinates. For a bijective S-box the Walsh coefficients of every component are multiples of 4, so the division by 4 maps them to integers and multiplies the cost by the constant $4^{-R}$, which does not change any comparison. Also $W_{f_i}(0)=0$, so the term $\omega=0$ does not contribute. The indicator is kept to state the cost for a general threshold $X$.

\subsection{Algorithm 1: deterministic hill climbing}

Algorithm~\ref{alg:hc} starts from a random bijective permutation of $\{0,\dots,255\}$ and explores swaps of two S-box entries, which preserve bijectivity. The pairs $(a,b)$, $0\le a<b\le 255$, are visited in lexicographic order, restarting from $(0,1)$ after the last pair. A swap is accepted if it does not increase the cost; moves of equal cost are therefore accepted. The search stops when $\acnl(S)\ge 112$, after 2{,}000 consecutive rejected swaps, or after 20{,}000 iterations, where an iteration is one cost evaluation. Neither the neighbourhood order nor the acceptance rule involves randomness, so the result is determined by the initial S-box. After each swap the Walsh spectra are updated incrementally: exchanging $S(x_1)$ and $S(x_2)$ changes $W_{v\cdot S}(\omega)$ by $\bigl((-1)^{v\cdot S(x_2)}-(-1)^{v\cdot S(x_1)}\bigr)\bigl((-1)^{\omega\cdot x_1}-(-1)^{\omega\cdot x_2}\bigr)$.

\begin{algorithm}[t]
\caption{Deterministic hill climbing with the coordinate WHS cost}\label{alg:hc}
\begin{algorithmic}[1]
\Require initial bijective S-box $S$ (a random permutation in this work)
\State $c\gets C_{\mathrm{coord}}(S)$; $(a,b)\gets(0,1)$; $it\gets 0$; $rej\gets 0$
\While{$it<20000$ \textbf{and} $rej<2000$ \textbf{and} $\acnl(S)<112$}
  \State $S'\gets S$ with $S[a]$ and $S[b]$ exchanged; $c'\gets C_{\mathrm{coord}}(S')$
  \If{$c'\le c$} $S\gets S'$; $c\gets c'$; $rej\gets 0$ \Else\ $rej\gets rej+1$ \EndIf
  \State $b\gets b+1$; \textbf{if} $b=256$ \textbf{then} $a\gets a+1$; $b\gets a+1$; \textbf{if} $a=255$ \textbf{then} $(a,b)\gets(0,1)$
  \State $it\gets it+1$
\EndWhile
\State \Return $S$
\end{algorithmic}
\end{algorithm}

\subsection{Algorithm 2: coordinate-by-coordinate construction}

Algorithm~\ref{alg:cbc} constructs $f_0,\dots,f_7$ one after another. After $k$ coordinates, the inputs are partitioned into $2^k$ fibers of size $2^{8-k}$, the sets of inputs $x$ sharing $(f_0(x),\dots,f_{k-1}(x))$. Coordinate $f_k$ must be balanced on every fiber. After the eighth coordinate every fiber contains one input, so $S(x)=(f_0(x),\dots,f_7(x))$ is a permutation by construction. Each $f_k$ is searched by simulated annealing on the cost~(\ref{eq:whs}) of that single function ($R=12$, $X=0$). A move exchanges a 0 and a 1 inside one fiber, which preserves balance on every fiber, and the Walsh spectrum is updated incrementally. The search of a coordinate stops when its nonlinearity reaches 116 or when the budget is spent, and keeps the best function found. Plain local search with the same moves was also tested and reached lower values (Section~\ref{subsec:beyond}). Dimitrov's second algorithm~\cite{dimitrov2020} also modifies one coordinate at a time, but within a complete S-box; here the coordinates are fixed sequentially, each balanced on the fibers of the previous ones.

\begin{algorithm}[t]
\caption{Coordinate-by-coordinate construction with the WHS cost}\label{alg:cbc}
\begin{algorithmic}[1]
\Require move budget $M=2\cdot10^5$ and $r=3$ restarts per coordinate; target $\NL=116$
\State $\ell(x)\gets 0$ for all $x\in\F^8$ \Comment{fiber label}
\For{$k=0,\dots,7$}
  \State $\mathcal F\gets$ classes of inputs with equal $\ell$ \Comment{$2^k$ fibers of size $2^{8-k}$}
  \For{$r$ restarts}
    \State $f\gets$ random function balanced on every fiber of $\mathcal F$; $T\gets 0.02\,C_{12,0}(f)$
    \For{$M$ moves}
      \State choose at random a fiber $F\in\mathcal F$ and $p,q\in F$ with $f(p)=0$, $f(q)=1$
      \State $\Delta\gets C_{12,0}(f')-C_{12,0}(f)$, where $f'$ is $f$ with $f(p)$ and $f(q)$ exchanged
      \If{$\Delta\le 0$ \textbf{or} $\mathrm{rand}()<e^{-\Delta/T}$} $f\gets f'$; keep $f$ if it is the best so far; \textbf{stop} if $\NL(f)=116$ \EndIf
      \State $T\gets 0.9999\,T$
    \EndFor
  \EndFor
  \State $f_k\gets$ best function found; $\ell(x)\gets 2\ell(x)+f_k(x)$ for all $x$
\EndFor
\State \Return $S$ with $S(x)=\ell(x)$
\end{algorithmic}
\end{algorithm}

\subsection{Experimental protocol}\label{subsec:protocol}

\paragraph{Initial S-boxes and budget.} Run $s\in\{1,\dots,100\}$ starts from the permutation obtained by shuffling $(0,\dots,255)$ with Python's \texttt{random.Random(s)}. Every configuration of Section~\ref{subsec:searches} uses the same 100 initial S-boxes (30 for the cost-parameter sweep and the combined cost) and the same budget of 20{,}000 cost evaluations, unless stated otherwise.

\paragraph{Configurations.} With the coordinate cost: Algorithm~\ref{alg:hc} as stated; Algorithm~\ref{alg:hc} without the no-improvement stop; Algorithm~\ref{alg:hc} restarted from a new random permutation after each no-improvement stop, within the same total budget; and simulated annealing. With the full cost: hill climbing with the sweep of Algorithm~\ref{alg:hc}, and simulated annealing, which is the strategy of SBGen~\cite{kuznetsov2024sbgen}; it was implemented here so that it runs from the same initial S-boxes and budget. Two multi-objective variants: the combined cost $C_{\mathrm{coord}}+\lambda\,C_{\mathrm{other}}$, where $C_{\mathrm{other}}$ sums the terms of the 247 non-coordinate components, with $\lambda\in\{10^{-7},\dots,10^{-2}\}$ and the search and stopping rules of Algorithm~\ref{alg:hc}; and a two-phase search, which runs Algorithm~\ref{alg:hc} and then a second sweep with $C_{\mathrm{full}}$ (20{,}000 further evaluations, 2{,}000 rejections) that only accepts swaps keeping the nonlinearity of every coordinate. Simulated annealing uses random swaps and the temperature $T=\tau\,c$, proportional to the current cost $c$ because with $R=12$ the cost spans many orders of magnitude. The factor $\tau$ decreases geometrically from $\tau_0\in\{0.005,0.02,0.05\}$ to $10^{-3}\tau_0$ over the budget, and the best S-box found is returned.

\paragraph{Statistics.} A run succeeds if its final S-box has $\acnl(S)\ge 112$ (one run of the parameter sweep ended at 112.25; all other successful runs end at 112). Success rates are given with Wilson 95\% confidence intervals and means with 95\% $t$-intervals.

\paragraph{Implementation and hardware.} All searches were implemented in Python~3 with NumPy and run in the SageMath~10.9 Docker image, on a laptop with an Intel Core Ultra 7 255H processor (16 cores) and 32~GB of memory, with Docker limited to 16~GB. Fourteen runs were executed in parallel for the statistics. Measured separately with a single process, generating one S-box took 0.6~s on average with Algorithm~\ref{alg:hc} (runs 1--10) and 33~s with Algorithm~\ref{alg:cbc} (runs 1--3). The properties of the S-boxes (coordinate nonlinearities, $\NL(S)$, $\delta(S)$, $LP$, SAC, BIC) were computed with NumPy for the statistics over runs and with an independent SageMath implementation for Table~\ref{tab:lit}; both give identical values on the S-boxes of this work.

\paragraph{Use of language models.} Claude (Anthropic) was used as an assistant to draft and edit parts of the text, to implement the experiment scripts, and to search for and check references. All text, code and results were reviewed and verified by the author.

\section{Results}\label{sec:results}

\subsection{Algorithm 1 and other searches at the same budget}\label{subsec:searches}

Table~\ref{tab:searches} summarizes all configurations. The 100 initial permutations have $\acnl(S)=103.50\pm0.21$, $\NL(S)=92.80\pm0.41$ and $\delta(S)=11.36\pm0.24$ on average.

\begin{table}[t]
\centering\footnotesize
\caption{Searches from the same seeded random permutations with 20{,}000 cost evaluations. Success: runs with final $\acnl(S)\ge112$, out of 100 (30 where marked $^{*}$), with Wilson 95\% interval. Other columns: mean $\pm$ 95\% $t$-interval over the runs. Iterations: mean number of cost evaluations to reach 112, over the successful runs. The ranges of $\NL(S)$ are given in the text.}\label{tab:searches}
\setlength{\tabcolsep}{3pt}
\begin{tabular}{@{}lcccccc@{}}
\toprule
Search & Success & 95\% CI & $\acnl(S)$ & $\NL(S)$ & $\delta(S)$ & Iterations \\
\midrule
\multicolumn{7}{@{}l}{\textit{Coordinate cost, Eq.~(\ref{eq:coord})}} \\
Alg.~\ref{alg:hc} (hill climbing) & 95 & 0.89--0.98 & $111.98\pm0.01$ & $92.84\pm0.39$ & $11.08\pm0.23$ & $10{,}318\pm518$ \\
Alg.~\ref{alg:hc}, no rejection stop & 100 & 0.96--1.00 & $112.00$ & $92.90\pm0.38$ & $11.08\pm0.23$ & $10{,}552\pm538$ \\
Alg.~\ref{alg:hc} with restarts & 95 & 0.89--0.98 & $111.98\pm0.01$ & $92.90\pm0.39$ & $11.10\pm0.23$ & $10{,}318\pm518$ \\
Annealing, $\tau_0=0.005$ & 100 & 0.96--1.00 & $112.00$ & $93.06\pm0.38$ & $10.92\pm0.22$ & $6{,}979\pm378$ \\
Annealing, $\tau_0=0.02$ & 100 & 0.96--1.00 & $112.00$ & $92.68\pm0.41$ & $10.84\pm0.22$ & $7{,}849\pm340$ \\
Annealing, $\tau_0=0.05$ & 100 & 0.96--1.00 & $112.00$ & $92.78\pm0.45$ & $11.00\pm0.21$ & $10{,}327\pm380$ \\
Alg.~\ref{alg:hc}, 8{,}000 iterations (Ceibaco)\textsuperscript{a} & 18 & 0.12--0.27 & $111.58\pm0.06$ & $92.80\pm0.45$ & $11.26\pm0.25$ & $6{,}859\pm285$ \\
\midrule
\multicolumn{7}{@{}l}{\textit{Full cost over the 255 components}} \\
Hill climbing & 0 & 0.00--0.04 & $105.73\pm0.12$ & $101.86\pm0.10$ & $9.64\pm0.18$ & -- \\
Annealing, $\tau_0=0.005$ & 0 & 0.00--0.04 & $105.92\pm0.10$ & $101.92\pm0.08$ & $9.42\pm0.21$ & -- \\
Annealing, $\tau_0=0.02$ & 0 & 0.00--0.04 & $105.95\pm0.12$ & $101.90\pm0.09$ & $9.40\pm0.21$ & -- \\
Annealing, $\tau_0=0.05$ & 0 & 0.00--0.04 & $105.88\pm0.12$ & $101.92\pm0.08$ & $9.44\pm0.20$ & -- \\
Annealing, $\tau_0=0.02$, $2\cdot10^5$ eval.$^{*}$ & 0 & 0.00--0.11 & $106.18\pm0.20$ & $102.53\pm0.34$ & $9.13\pm0.38$ & -- \\
\midrule
\multicolumn{7}{@{}l}{\textit{Combined cost $C_{\mathrm{coord}}+\lambda C_{\mathrm{other}}$, search of Alg.~\ref{alg:hc}}} \\
$\lambda=10^{-7}$$^{*}$ & 28 & 0.79--0.98 & $111.98\pm0.02$ & $92.93\pm0.78$ & $11.13\pm0.51$ & $10{,}512\pm1{,}013$ \\
$\lambda=10^{-6}$$^{*}$ & 29 & 0.83--0.99 & $111.99\pm0.02$ & $93.13\pm0.73$ & $11.20\pm0.51$ & $10{,}311\pm937$ \\
$\lambda=10^{-5}$$^{*}$ & 29 & 0.83--0.99 & $111.98\pm0.03$ & $93.13\pm0.64$ & $10.87\pm0.38$ & $9{,}802\pm1{,}054$ \\
$\lambda=10^{-4}$$^{*}$ & 30 & 0.89--1.00 & $112.00$ & $95.13\pm0.54$ & $11.00\pm0.47$ & $10{,}537\pm1{,}160$ \\
$\lambda=10^{-3}$$^{*}$ & 11 & 0.22--0.54 & $111.72\pm0.10$ & $98.33\pm0.35$ & $10.20\pm0.30$ & $15{,}128\pm2{,}680$ \\
$\lambda=10^{-2}$$^{*}$ & 0 & 0.00--0.11 & $110.13\pm0.08$ & $100.27\pm0.26$ & $10.00\pm0.20$ & -- \\
\midrule
\multicolumn{7}{@{}l}{\textit{Two phases}} \\
Alg.~\ref{alg:hc}, then full cost\textsuperscript{b} & 95 & 0.89--0.98 & $111.98\pm0.01$ & $96.90\pm0.27$ & $10.52\pm0.17$ & $10{,}318\pm518$ \\
\bottomrule
\end{tabular}

\smallskip
\begin{minipage}{\linewidth}\footnotesize
\textsuperscript{a}No stopping rule; 20 runs reached 112 at some point, 18 ended there. \textsuperscript{b}Second phase: full cost, accepting only swaps that keep the nonlinearity of every coordinate; up to $2\times 20{,}000$ evaluations.
\end{minipage}
\end{table}

\paragraph{Coordinate cost.} Algorithm~\ref{alg:hc} reached 112 in 95 of the 100 runs, after 10{,}318 iterations on average; in every successful run all eight coordinates have nonlinearity 112, and $\NL(S)$ lies between 86 and 96, as for the coordinate cost with annealing (84--96). The five other runs were stopped by the no-improvement threshold at $\acnl(S)=111.5$ or $111.75$. Without this threshold, all 100 runs reached 112 within the budget (10{,}552 iterations on average). Restarts did not change the outcome. The five stalled runs stopped after 8{,}132 to 14{,}380 evaluations, and the remaining 5{,}620 to 11{,}868 evaluations, two restarts in each case, did not suffice to reach 112 from a new permutation. Removing the no-improvement stop, so that the stalled search continues from where it is, was more effective. Simulated annealing with the same cost reached 112 in all runs and was faster for small $\tau_0$ (6{,}979 iterations on average for $\tau_0=0.005$). The deterministic order of Algorithm~\ref{alg:hc} is therefore not what makes the search succeed, and it is not the fastest choice. Its advantage is that the result is a function of the initial S-box only. The coordinate cost is what makes the target reachable.

\begin{figure}[t]
\centering
\includegraphics[width=\textwidth]{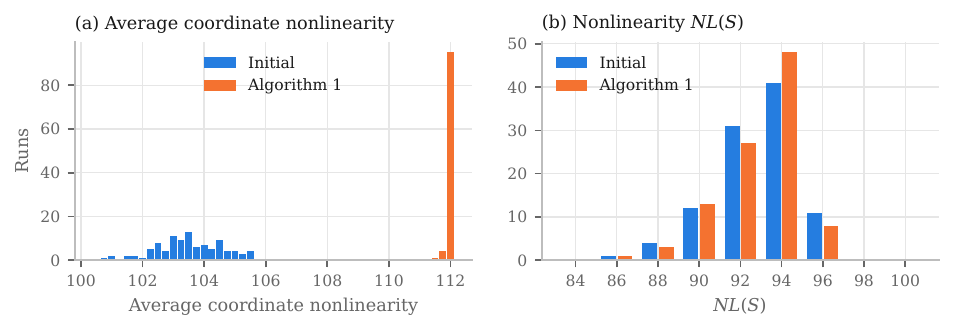}
\caption{Initial and final values of Algorithm~\ref{alg:hc} over the 100 seeded runs: (a) average coordinate nonlinearity; (b) overall nonlinearity $\NL(S)$.}\label{fig:distributions}
\end{figure}

\begin{figure}[t]
\centering
\includegraphics[width=\textwidth]{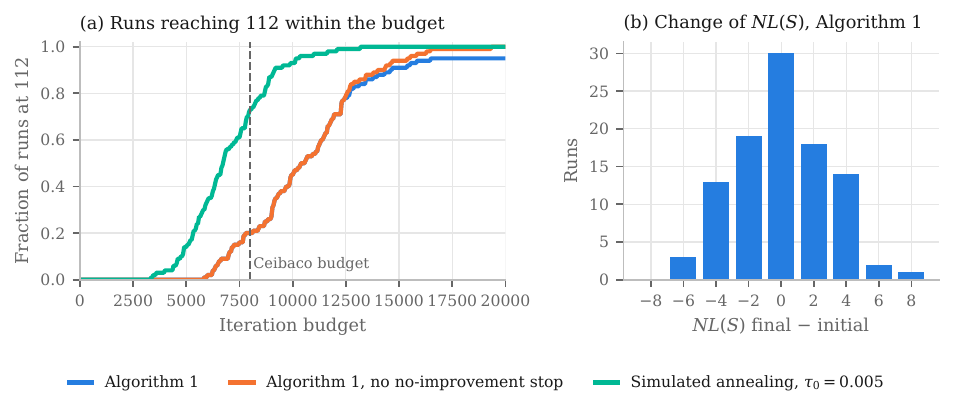}
\caption{(a) Fraction of the 100 runs with $\acnl(S)=112$ within a given number of iterations, for Algorithm~\ref{alg:hc}, Algorithm~\ref{alg:hc} without the no-improvement stop (the two curves coincide until the stalled runs stop) and simulated annealing with the coordinate cost. The dashed line marks the 8{,}000 iterations of Ceibaco (Section~\ref{sec:ceibaco}). (b) Change of $\NL(S)$ in the 100 runs of Algorithm~\ref{alg:hc}.}\label{fig:budget}
\end{figure}

Figure~\ref{fig:distributions} shows the effect of Algorithm~\ref{alg:hc} on the 100 initial S-boxes. The average coordinate nonlinearity moves from 100.75--105.5 to 112 (111.5 or 111.75 in the five stalled runs), whereas the distribution of $\NL(S)$ is almost unchanged. Figure~\ref{fig:budget}(a) gives the fraction of runs that reach 112 within a given number of iterations. No run reaches it before 5{,}000 iterations with hill climbing, and 20 runs reach it within 8{,}000; annealing with $\tau_0=0.005$ reaches it in 73 runs within 8{,}000. Figure~\ref{fig:budget}(b) shows that $\NL(S)$ changes by between $-6$ and $+8$ in a run, and is unchanged in 30 of the 100 runs.

\paragraph{Full cost.} With the full WHS cost, no run reached 112, with either hill climbing or simulated annealing: the final $\acnl(S)$ was $105.7$--$106.0$ on average and at most 107.25. In exchange, $\NL(S)$ rose to about 102 (between 100 and 102) and $\delta(S)$ fell to 9.4--9.6 on average. With ten times the budget ($2\cdot10^5$ evaluations, 30 runs), annealing with the full cost reached $\NL(S)=102.53\pm0.34$ (between 102 and 104) and $\acnl(S)=106.18\pm0.20$. The two costs thus show the trade-off between the two measures. The coordinate cost concentrates the search on 8 components and leaves the other 247, and with them $\NL(S)$ and $\delta(S)$, at the level of a random permutation. The full cost spreads the search over all components and raises $\NL(S)$ at the expense of the coordinates.

\paragraph{Combined cost and two phases.} The combined cost interpolates between the two. For $\lambda\le10^{-5}$ it behaves like the coordinate cost. For $\lambda=10^{-4}$ all 30 runs still reached 112, with $\NL(S)=95.13\pm0.54$, and for $\lambda=10^{-3}$ only 11 of 30 did, with $\NL(S)=98.33\pm0.35$. The two-phase search reached 112 in 95 of 100 runs, as Algorithm~\ref{alg:hc} does, and then raised $\NL(S)$ from 92.84 to 96.90 on average (between 92 and 100) while keeping every coordinate at its value. Neither variant approaches the $\NL(S)$ of algebraic constructions (112), but both show that the coordinate cost can be combined with a component-wide objective at a moderate cost.

\begin{figure}[t]
\centering
\includegraphics[width=\textwidth]{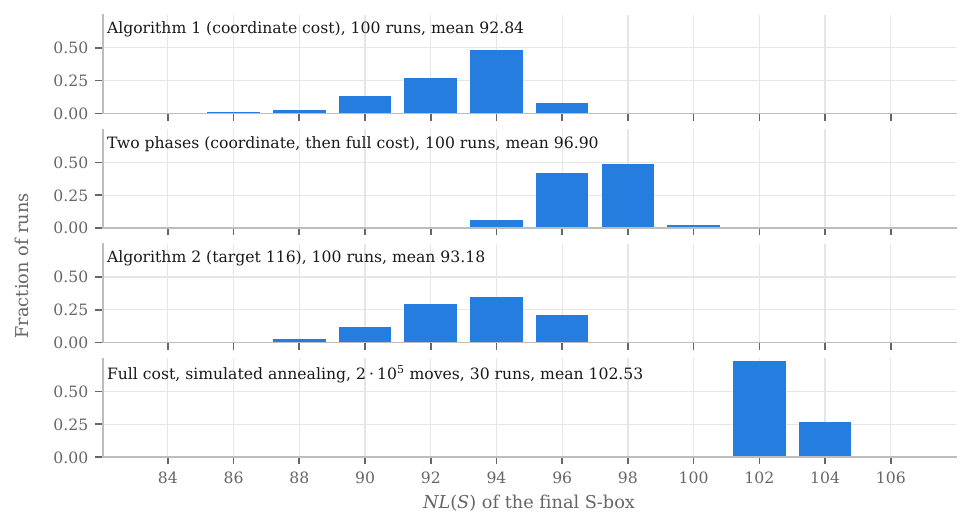}
\caption{Distribution of $\NL(S)$ of the final S-boxes of Algorithm~\ref{alg:hc}, of the two-phase search, of Algorithm~\ref{alg:cbc} (Section~\ref{subsec:beyond}) and of simulated annealing with the full cost and $2\cdot10^5$ evaluations.}\label{fig:nls}
\end{figure}

Figure~\ref{fig:nls} summarizes the final $\NL(S)$ of the searches. The coordinate-based searches, Algorithm~\ref{alg:hc} and Algorithm~\ref{alg:cbc}, stay at the values of random permutations (86--96). The second phase moves the distribution to 92--100, with 91 of the 100 runs at 96 or 98, and the full cost with the longer budget to 102--104.

\subsection{Sensitivity to the cost parameters}\label{subsec:rx}

Table~\ref{tab:rx} gives the success rate of Algorithm~\ref{alg:hc} for $R\in\{4,8,12,16\}$ and $X\in\{0,16,24,32\}$ over 30 runs. With $X=0$ the result is insensitive to $R$ between 8 and 16 (28 to 30 successes), and $R=12$, $X=0$, the configuration of Kuznetsov et al.~\cite{kuznetsov2024}, is among the best. With 30 runs, differences of one or two successes are within the confidence intervals. The threshold $X=32$ consistently degrades the search (11 to 14 successes): coefficients of magnitude 32, the largest allowed by the target, no longer contribute to the cost, so a swap that reduces their number is not rewarded. Small exponents work best with an intermediate threshold ($R=4$, $X=24$: 29 successes with the fewest iterations).

\begin{table}[t]
\centering\small
\caption{Algorithm~\ref{alg:hc} with the coordinate cost for several $R$ and $X$ (30 runs each, 20{,}000 evaluations): runs reaching $\acnl(S)=112$ and, in parentheses, the mean number of iterations of the successful runs.}\label{tab:rx}
\begin{tabular}{@{}lcccc@{}}
\toprule
 & $X=0$ & $X=16$ & $X=24$ & $X=32$ \\
\midrule
$R=4$ & 23 (14{,}702) & 27 (12{,}322) & 29 (9{,}105) & 14 (12{,}574) \\
$R=8$ & 30 (10{,}100) & 29 (10{,}922) & 28 (12{,}364) & 11 (15{,}322) \\
$R=12$ & 28 (10{,}419) & 26 (13{,}018) & 23 (11{,}765) & 11 (15{,}017) \\
$R=16$ & 28 (11{,}636) & 24 (12{,}333) & 23 (11{,}765) & 11 (15{,}017) \\
\bottomrule
\end{tabular}
\end{table}

\subsection{Average coordinate nonlinearity beyond 112}\label{subsec:beyond}

In a single exploratory run with the target raised to 116, Algorithm~\ref{alg:hc} did not progress beyond 112 within the budget. Algorithm~\ref{alg:cbc} does. Over 100 runs it reached $\acnl(S)=115.31\pm0.03$ (between 114.75 and 115.75), with 5.22 coordinates at 116 per S-box on average and the others at 114. Every run exceeds the 114.5 of Dimitrov~\cite{dimitrov2020}. The S-box of the best run has $\acnl(S)=115.75$, $\NL(S)=96$ and $\delta(S)=12$; it is given in Appendix~\ref{app:sboxes}. Over the 100 runs, $\NL(S)=93.18\pm0.41$ and $\delta(S)=10.90\pm0.24$ on average, again at the level of a random permutation. With plain local search instead of annealing (30 runs), the first, least constrained coordinates reached 116 faster, but the search stalled earlier on the constrained ones: 3.8 coordinates at 116 on average against 5.1, and $\acnl(S)=114.88$ against $115.28$ on the same 30 seeds. The last coordinates are the most constrained, since they must be balanced on fibers of 8, 4 or 2 inputs. Coordinates $f_0$ to $f_3$ reached 116 in 98 to 100 of the 100 runs, $f_4$ in 80, $f_5$ in 36, $f_6$ in 9, and $f_7$ in none; no coordinate stayed below 114. The algebraic construction of Duong and Pham~\cite{duong2025} attains 116 for all eight coordinates, together with $\NL(S)=108$ and $\delta(S)=6$ (Table~\ref{tab:lit}).

\subsection{Comparison with published S-boxes}\label{subsec:lit}

\paragraph{Transcription and validation.} The S-box tables of 14 published works were transcribed and all criteria recomputed with the same implementation, rather than quoting the values reported by the authors. The selection covers optimization-based~\cite{dimitrov2020,jassim2026,ustun2026}, chaos-based~\cite{cassal2019,lambic2020,liu2018,alexan2025,ullah2025,said2026} and algebraic~\cite{razaq2017,zhu2023,alali2024,abbasi2025,jamal2025,duong2025} constructions, mostly designs for image encryption published in 2024--2026. Each transcription was validated in two ways. First, the text layer of each source PDF was extracted, and every row of 16 values of the transcribed table was searched for, in order, in the sequence of numbers of the article. All 17 S-boxes passed this check; in one table the extracted text had lost the spaces of one row, and the digit sequence matched. Second, the recomputed values were compared with those reported in each article (for 4 of the 14 works the article reports no value that can be compared). They agree for all S-boxes except the two of Said et al.~\cite{said2026}; for two works~\cite{razaq2017,dimitrov2020} the coordinate nonlinearities agree in reversed order, because the coordinates are numbered from the least significant bit. For Said et al., the tables printed in the article (their Tables 3 and 6) give $\acnl(S)=105.50$ for both S-boxes, whereas the article reports 112.75. Composing their printed chaos-generated S-boxes with their printed permutation maps, in either order, gives 103.25--104.25. Table~\ref{tab:lit} uses the printed tables. A preliminary version of this comparison had used the permutation map of their Table~4 in place of the S-box of Table~3; this has been corrected.

\begin{table}[t]
\centering\footnotesize
\caption{Properties of the S-boxes of this work and of published S-boxes, all computed with the same implementation from the S-box tables. Coordinate nonlinearity: average and minimum; SAC: mean of the dependence matrix; BIC-NL and BIC-SAC: means over the 28 pairs of output bits; FP: fixed points. The row ``mean of 100 runs'' gives means over the 100 runs of Algorithm~\ref{alg:hc} (95 of which reached 112).}\label{tab:lit}
\setlength{\tabcolsep}{3pt}
\begin{tabular}{@{}lccccccccc@{}}
\toprule
S-box & \multicolumn{2}{c}{Coord.\ NL} & $\NL(S)$ & $\delta(S)$ & LP & SAC & BIC-NL & BIC-SAC & FP \\
\cmidrule(lr){2-3}
 & avg & min & & & & & & & \\
\midrule
\multicolumn{10}{@{}l}{\textit{This work}} \\
Alg.~\ref{alg:hc}, run 1 & 112.00 & 112 & 94 & 10 & 0.1328 & 0.5027 & 103.14 & 0.5051 & 2 \\
Alg.~\ref{alg:hc}, mean of 100 runs & 111.98 & 111.90 & 92.84 & 11.08 & 0.1373 & 0.5020 & 103.48 & 0.5021 & 1.22 \\
Two-phase, run 1 & 112.00 & 112 & 98 & 10 & 0.1172 & 0.4980 & 103.64 & 0.5049 & 2 \\
Alg.~\ref{alg:cbc}, best of 100 runs (run 51) & 115.75 & 114 & 96 & 12 & 0.1250 & 0.5017 & 104.36 & 0.4970 & 1 \\
\midrule
\multicolumn{10}{@{}l}{\textit{Optimization-based}} \\
Dimitrov~\cite{dimitrov2020}, Alg.~1 (Fig.~7) & 114.00 & 114 & 96 & 10 & 0.1250 & 0.5000 & 103.86 & 0.4988 & 1 \\
Dimitrov~\cite{dimitrov2020}, Alg.~1 + 2 (Fig.~9) & 114.50 & 114 & 92 & 10 & 0.1406 & 0.5012 & 104.21 & 0.5047 & 1 \\
Jassim et al.~\cite{jassim2026} & 112.00 & 112 & 92 & 10 & 0.1406 & 0.5005 & 104.21 & 0.5045 & 11 \\
Ustun and Sahinkaya~\cite{ustun2026} & 110.00 & 110 & 94 & 8 & 0.1328 & 0.5022 & 104.21 & 0.4957 & 0 \\
\midrule
\multicolumn{10}{@{}l}{\textit{Chaos-based}} \\
Ullah et al.~\cite{ullah2025}, $S_1$ & 112.00 & 110 & 94 & 10 & 0.1328 & 0.5017 & 104.00 & 0.5027 & 2 \\
Lambi\'{c}~\cite{lambic2020} & 106.50 & 106 & 94 & 10 & 0.1328 & 0.5010 & 104.07 & 0.5005 & 0 \\
Said et al.~\cite{said2026}, $S_1$ (Table 3)\textsuperscript{a} & 105.50 & 104 & 92 & 12 & 0.1406 & 0.4993 & 103.86 & 0.4994 & 1 \\
Said et al.~\cite{said2026}, $S_2$ (Table 6)\textsuperscript{a} & 105.50 & 104 & 92 & 12 & 0.1406 & 0.4993 & 103.86 & 0.4994 & 1 \\
Liu et al.~\cite{liu2018} & 104.50 & 102 & 96 & 12 & 0.1250 & 0.4980 & 104.64 & 0.5075 & 0 \\
Alexan et al.~\cite{alexan2025} & 103.50 & 98 & 94 & 14 & 0.1328 & 0.5012 & 102.86 & 0.5003 & 0 \\
Cassal-Quiroga et al.~\cite{cassal2019} & 101.75 & 96 & 94 & 10 & 0.1328 & 0.5012 & 103.43 & 0.5066 & 0 \\
\midrule
\multicolumn{10}{@{}l}{\textit{Algebraic}} \\
Duong and Pham~\cite{duong2025}, S01 & 116.00 & 116 & 108 & 6 & 0.0781 & 0.5127 & 111.64 & 0.5103 & 0 \\
Zhu et al.~\cite{zhu2023} & 112.00 & 112 & 112 & 4 & 0.0625 & 0.5034 & 112.00 & 0.5040 & 0 \\
Alali et al.~\cite{alali2024} & 112.00 & 112 & 112 & 4 & 0.0625 & 0.5032 & 112.00 & 0.5057 & 1 \\
Abbasi et al.~\cite{abbasi2025} & 112.00 & 112 & 112 & 4 & 0.0625 & 0.5083 & 112.00 & 0.5057 & 2 \\
Jamal et al.~\cite{jamal2025} & 112.00 & 112 & 112 & 4 & 0.0625 & 0.4998 & 112.00 & 0.5040 & 0 \\
Razaq et al.~\cite{razaq2017} & 106.75 & 104 & 90 & 12 & 0.1484 & 0.5032 & 103.64 & 0.5074 & 0 \\
\midrule
\multicolumn{10}{@{}l}{\textit{References}} \\
Random permutation (run 1, initial) & 103.00 & 100 & 92 & 12 & 0.1406 & 0.5085 & 103.86 & 0.5045 & 2 \\
AES~\cite{daemen1999} & 112.00 & 112 & 112 & 4 & 0.0625 & 0.5049 & 112.00 & 0.5046 & 0 \\
\bottomrule
\end{tabular}

\smallskip
\begin{minipage}{\linewidth}\footnotesize
\textsuperscript{a}Computed from the tables printed in~\cite{said2026}; the article reports $\acnl(S)=112.75$ for both S-boxes (see text).
\end{minipage}
\end{table}

\paragraph{Results.} Table~\ref{tab:lit} shows three groups. The algebraic constructions based on inversion or related transformations over $\mathrm{GF}(2^8)$~\cite{zhu2023,alali2024,abbasi2025,jamal2025} reach $\acnl(S)=112$ together with $\NL(S)=112$ and $\delta(S)=4$, the values of AES, by construction. The construction of Duong and Pham~\cite{duong2025} reaches $\acnl(S)=116$ with $\NL(S)=108$ and $\delta(S)=6$. All other S-boxes, including those of this work and the coset-diagram construction of Razaq et al.~\cite{razaq2017}, have $\NL(S)$ between 90 and 98 and $\delta(S)$ between 8 and 14, close to the values of a random permutation. In this group, $\acnl(S)$ ranges from 101.75 to 115.75. The highest values are those of Algorithm~\ref{alg:cbc} (115.75 for its best run, 115.31 on average) and of the S-boxes of Dimitrov~\cite{dimitrov2020} (114 and 114.5), followed by 112 for Algorithm~\ref{alg:hc}, for the framework of Jassim et al.~\cite{jassim2026} and for $S_1$ of Ullah et al.~\cite{ullah2025}. For the S-boxes of this work, SAC and BIC-SAC are close to the ideal 0.5, and BIC-nonlinearity lies within the range of the group (101.9--104.6 over the 100 runs of Algorithm~\ref{alg:hc}). The two-phase S-box of run 1 keeps 112 in every coordinate with $\NL(S)=98$, the highest value in this group. Every S-box of Table~\ref{tab:lit} outside the inversion-based group has $\acnl(S)>\NL(S)$. For the S-boxes with $\acnl(S)\ge 112$, the difference is between 14 and 22.5, except for the construction of Duong and Pham (8). This is why $\acnl(S)$ alone does not characterize the resistance of an S-box to linear cryptanalysis.

\section{Availability in Ceibaco and image encryption demonstration}\label{sec:ceibaco}

\subsection{Ceibaco}

Several tools support S-box research: libraries and command-line tools for generation and evaluation such as GET and SET~\cite{picek2015thesis,picek2014get}, BSAT~\cite{behera2021bsat} and SBGen~\cite{kuznetsov2024sbgen}; desktop applications for chaos-based S-boxes~\cite{ozkaynak2020,aydin2024}; and an online platform for S-box and image encryption analysis~\cite{aydin2026}. Ceibaco~\cite{martinez2023,martinez2024webapi} is a free web platform, developed by the author, for the generation and evaluation of bijective S-boxes, with a graphical interface and a REST API (\url{https://ceibaco.azurewebsites.net/sboxevolution}; API documentation at \url{https://ceibaco.azurewebsites.net/swagger/index.html}). These tools differ mainly in how they are accessed and in the tasks they combine: libraries and command-line tools are called from the user's own programs, desktop applications are installed locally, and web platforms are used from the browser. Table~\ref{tab:tools} summarizes their features.

\begin{table}[t]
\centering\small
\caption{Features of tools for S-box generation and image encryption.}\label{tab:tools}
\setlength{\tabcolsep}{3pt}
\begin{tabular}{@{}lcccccc@{}}
\toprule
Feature & SageMath & GET/SET & SBGen & Desktop & Online & Ceibaco \\
 & & & & tools & platform & \\
 & & \cite{picek2015thesis,picek2014get} & \cite{kuznetsov2024sbgen} & \cite{ozkaynak2020,aydin2024} & \cite{aydin2026} & \cite{martinez2023} \\
\midrule
Web-based access & No & No & No & No & Yes & Yes \\
REST API & No & No & No & No & No\textsuperscript{a} & Yes \\
No installation required & No & No & No & No & Yes & Yes \\
Graphical interface & No & No & No & Yes & Yes & Yes \\
S-box generation & Yes & Yes & Yes & Yes & No & Yes \\
S-box property evaluation & Partial & Yes & Partial\textsuperscript{b} & Yes & Yes & Yes \\
Image encryption & No & No & No & No & Yes & Yes \\
Image encryption metrics & No & No & No & No & Yes & Partial\textsuperscript{c} \\
\bottomrule
\end{tabular}

\smallskip
\begin{minipage}{\linewidth}\footnotesize
\textsuperscript{a}Not described in~\cite{aydin2026}. \textsuperscript{b}Nonlinearity, differential uniformity and algebraic immunity. \textsuperscript{c}Histogram of the encrypted image.
\end{minipage}
\end{table}

\begin{figure}[!tp]
\centering
\begin{minipage}[b]{\textwidth}\centering
\includegraphics[width=\textwidth]{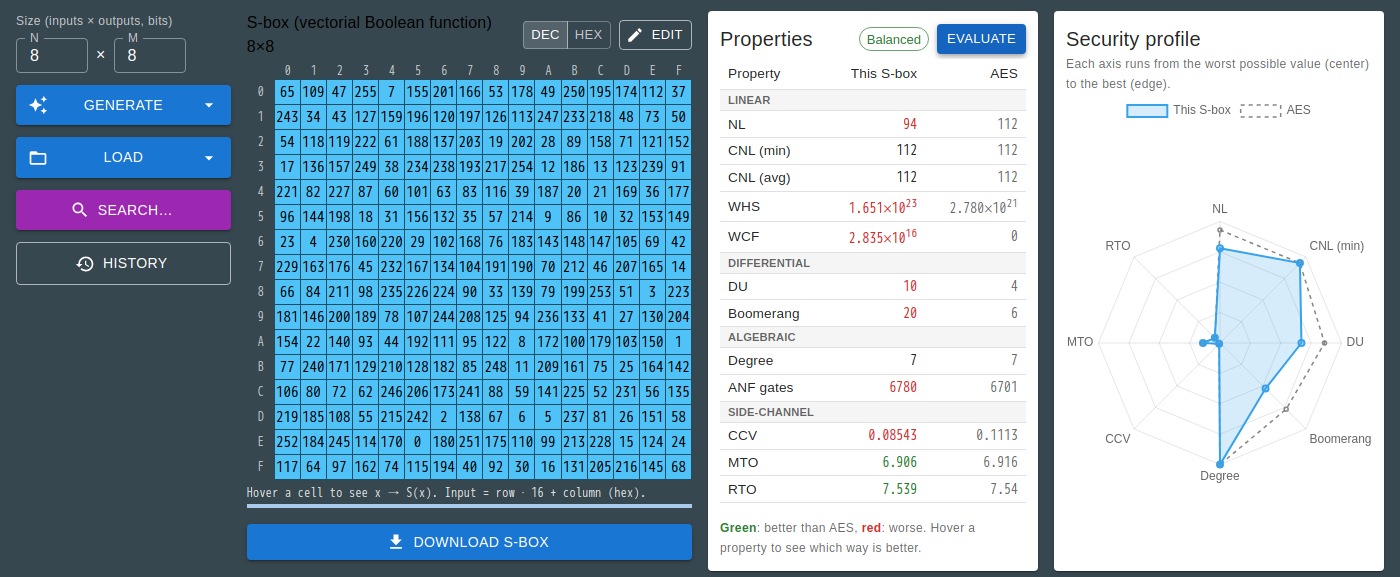}\\[2pt]
\small (a) S-box setup: the S-box of run 1 of Algorithm~\ref{alg:hc}, evaluated against AES
\end{minipage}\\[8pt]
\begin{minipage}[b]{0.34\textwidth}\centering
\includegraphics[width=\textwidth]{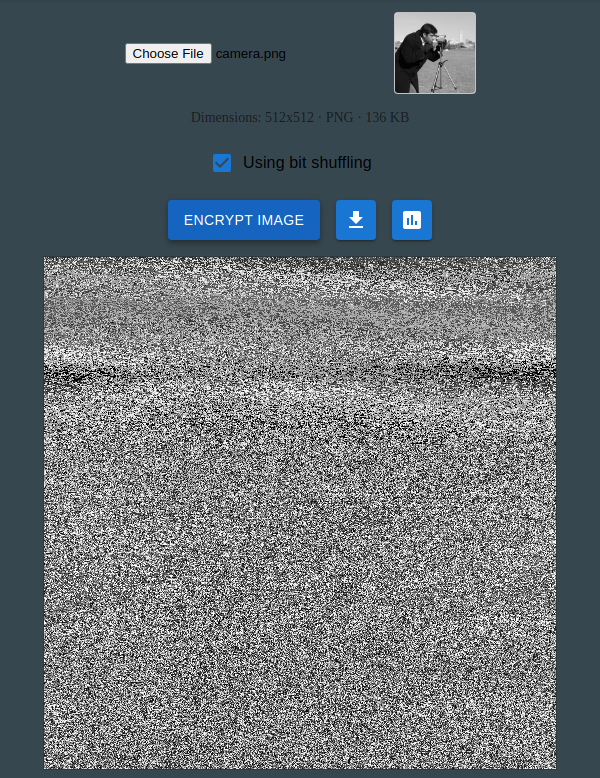}\\[2pt]
\small (b) Encryption of \emph{cameraman}
\end{minipage}\hspace{0.08\textwidth}
\begin{minipage}[b]{0.34\textwidth}\centering
\includegraphics[width=\textwidth]{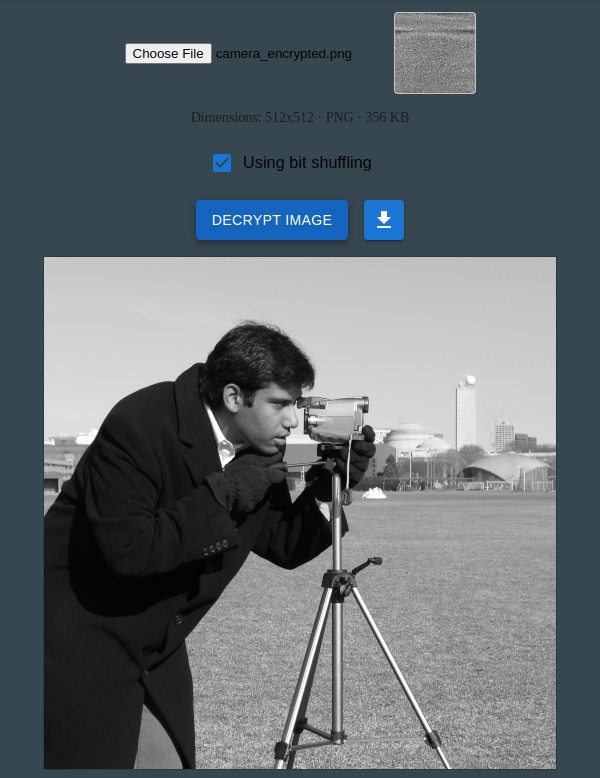}\\[2pt]
\small (c) Decryption of the image of (b)
\end{minipage}
\caption{Ceibaco web interface (beta-2 version, December 2026) with the S-box of run 1 of Algorithm~\ref{alg:hc} and bit shuffling. The decrypted image is identical to the original.}\label{fig:ceibaco}
\end{figure}

Algorithm~\ref{alg:hc} is available in the S-box search dialog of the platform as \emph{LS Coordinate WHS}, with $R=12$ and $X=0$. The platform runs it with a fixed budget of 8{,}000 iterations and without the target and no-improvement stops, to keep the response time of the web interface short. Algorithm~\ref{alg:cbc} is not implemented in the platform. With this configuration, over the 100 initial S-boxes of Section~\ref{subsec:searches}, 18 runs end at $\acnl(S)=112$ and the mean is $111.58\pm0.06$ (between 110.75 and 112). Twenty runs reach 112 within the 8{,}000 iterations, but in two of them the search continues past that point and accepts swaps that lower the cost while lowering the nonlinearity of a coordinate. S-boxes from the platform should therefore be expected to have $\acnl(S)$ close to, but not always equal to, 112. The results of Section~\ref{sec:results} require the stopping rules of Algorithm~\ref{alg:hc} and a budget of 20{,}000 iterations. S-boxes can also be loaded from a file and evaluated. Figure~\ref{fig:ceibaco}(a) shows the S-box of run 1 of Algorithm~\ref{alg:hc} loaded into the platform; the values it reports ($\NL(S)=94$, minimum and average coordinate nonlinearity 112, $\delta(S)=10$) agree with Table~\ref{tab:lit}.

\subsection{Image encryption demonstration}\label{subsec:demo}

The platform includes a simple image encryption demonstration that uses a generated S-box. It is not proposed as an image cipher, and it is described here completely so that its metrics can be reproduced.
\begin{enumerate}
\item \emph{Substitution.} The R, G and B values of each pixel are replaced through the S-box. With the optional bit shuffling, which was used here, the output bits are then permuted: bit $k$ of the output (bit 0 the least significant) is bit $\pi(k)$ of $S(x)$, with $(\pi(0),\dots,\pi(7))=(7,3,1,5,0,6,2,4)$. The resulting S-box $P\circ S$ has the same component functions as $S$, so its nonlinearity, differential and coordinate properties are those of $S$.
\item \emph{Pixel permutation.} The $N$ pixels are permuted by a Fisher--Yates procedure driven by the map $x_{k+1}=1.999\,x_k \bmod 1$ for $x_k<0.5$ and $x_{k+1}=1.999\,(1-x_k)\bmod 1$ otherwise, computed in single precision, with $x_0=0.3$ and 1{,}000 discarded iterations. For $i=N-1,\dots,1$, pixel $i$ is exchanged with pixel $(\lfloor 256\,x_k\rfloor \bmod 256)\bmod(i+1)$, where $x_k$ is the next value of the map.
\end{enumerate}
Decryption undoes the permutation and applies the inverse S-box. The scheme has no diffusion stage, and its only secret parameter would be the S-box itself.

The metrics were measured with the S-box of run 1 of Algorithm~\ref{alg:hc} and, as controls, with the AES S-box and with the random permutation of run 1 (its initial S-box), on two $512\times512$ public-domain test images of the scikit-image sample data, \emph{cameraman} (grayscale) and \emph{astronaut} (RGB, values averaged over the channels). Table~\ref{tab:img} reports the entropy of the histogram, the $\chi^2$ statistic against the uniform histogram, the correlation of horizontally, vertically and diagonally adjacent pixels, and NPCR and UACI between the encryptions of two images that differ by one grey level in the central pixel~\cite{wu2011npcr}.

\begin{table}[t]
\centering\small
\caption{Metrics of the Ceibaco demonstration (bit shuffling, default map) on two $512\times512$ images. Critical values at significance level 0.05: $\chi^2<293.25$; NPCR $\ge99.5893\%$; $33.3730\%\le$ UACI $\le33.5541\%$~\cite{wu2011npcr}. H, V, D: correlation of adjacent pixels.}\label{tab:img}
\setlength{\tabcolsep}{4pt}
\begin{tabular}{@{}llcccccc@{}}
\toprule
Image & S-box & Entropy & $\chi^2$ & H & V & D & NPCR / UACI (\%) \\
\midrule
Cameraman & none (plain image) & 7.2317 & 321349 & 0.9781 & 0.9853 & 0.9712 & \\
 & Algorithm~\ref{alg:hc}, run 1 & 7.2317 & 321349 & 0.0754 & 0.0186 & 0.0142 & 0.0004 / 0.0001 \\
 & AES & 7.2317 & 321349 & 0.0803 & 0.0219 & 0.0210 & 0.0004 / 0.0003 \\
 & random permutation & 7.2317 & 321349 & 0.0563 & 0.0171 & 0.0153 & 0.0004 / 0.0001 \\
\midrule
Astronaut & none (plain image) & 7.3723 & 856995 & 0.9801 & 0.9838 & 0.9713 & \\
 & Algorithm~\ref{alg:hc}, run 1 & 7.3723 & 856995 & 0.0638 & 0.0167 & 0.0153 & 0.0004 / 0.0001 \\
 & AES & 7.3723 & 856995 & 0.0587 & 0.0157 & 0.0134 & 0.0004 / 0.0002 \\
 & random permutation & 7.3723 & 856995 & 0.0527 & 0.0163 & 0.0129 & 0.0004 / 0.0001 \\
\bottomrule
\end{tabular}
\end{table}

The values are practically the same for the three S-boxes, so they reflect the scheme rather than the S-box. The substitution and the permutation reduce the correlation of adjacent pixels from about 0.98 to 0.013--0.080, the largest values being the horizontal ones, because the permutation moves a pixel by 175 positions (about one third of a row) in median. Entropy and $\chi^2$ are those of the plain image, because a bijective substitution and a permutation of positions leave the histogram counts unchanged. NPCR and UACI are close to zero, because a change in one pixel changes one pixel of the encrypted image. Reaching the ideal values of these metrics requires a diffusion stage and a key-dependent permutation, which the demonstration does not include. Its purpose is to show a generated S-box in operation, not to provide a secure cipher.

\section{Discussion and limitations}\label{sec:discussion}

\paragraph{Significance of the measure.} The coordinate cost raises the nonlinearity of 8 of the 255 components of an S-box. Its S-boxes reach the benchmark 112, and Algorithm~\ref{alg:cbc} exceeds it, but their $\NL(S)$ (about 93) and $\delta(S)$ (about 11) remain those of a random permutation. They are therefore far from the AES S-box and other inversion-based constructions in the properties that determine resistance to linear and differential cryptanalysis. The results support using $\acnl(S)$ only together with $\NL(S)$ and $\delta(S)$. When the average coordinate nonlinearity is required, as in many image encryption designs, the two-phase search or the combined cost gives a higher $\NL(S)$ at the same $\acnl(S)$.

\paragraph{Search strategy.} The comparison at equal budget shows that the cost function, not the search strategy, makes 112 reachable. Simulated annealing with the coordinate cost is faster than the deterministic sweep, while the full cost fails with either strategy. The deterministic sweep is kept as the main method because its result depends only on the initial S-box.

\paragraph{Key-derived S-boxes.} Because Algorithm~\ref{alg:hc} is deterministic, an S-box can be regenerated from its initial permutation, for instance one derived from a key. The secrecy of such an S-box then rests entirely on the derivation of the initial permutation. Whether the optimized S-boxes leak information about it, and how related initial permutations translate into related S-boxes, has not been analysed. No security claim is made for key-derived S-boxes.

\paragraph{Scope.} Only bijective $8\times 8$ S-boxes were studied. The budgets were small (20{,}000 evaluations for Algorithm~\ref{alg:hc}, $3\times 2\cdot10^5$ moves per coordinate for Algorithm~\ref{alg:cbc}), so larger budgets may raise the values reported for Algorithm~\ref{alg:cbc} and for the full cost.

\section{Conclusion}\label{sec:conclusion}

A WHS cost restricted to the coordinate functions of an S-box reaches the average coordinate nonlinearity 112, the AES benchmark, from random permutations within 20{,}000 evaluations: in 95 of 100 runs with the deterministic hill climbing of Algorithm~\ref{alg:hc}, and in all runs without its no-improvement stop or with simulated annealing. The usual WHS cost over all components does not reach this value with the same budget. A coordinate-by-coordinate construction goes beyond the benchmark, to an average of 115.31. In all cases, the overall nonlinearity and the differential uniformity remain at the level of a random permutation unless a component-wide objective is added. The two-phase search raises $\NL(S)$ to 96.90 while keeping 112 in every coordinate. These results, and the comparison with 17 published S-boxes recomputed under identical conditions, indicate that the average coordinate nonlinearity should be reported together with $\NL(S)$ and $\delta(S)$. Future work includes cost functions that combine the coordinate objective with $\NL(S)$ and $\delta(S)$ more effectively, larger budgets for the coordinate-by-coordinate construction, and S-boxes of other sizes.

\section*{Statements}

\textbf{Competing interests.} The author is the developer of the Ceibaco platform, which is freely available and in which Algorithm~\ref{alg:hc} is implemented. There are no financial interests.

\textbf{Data and code availability.} The algorithms are fully specified in Section~\ref{sec:methods}, the initial S-boxes are reproducible from the seeds, the S-boxes of this work are given in Appendix~\ref{app:sboxes}, and the image encryption scheme is specified in Section~\ref{subsec:demo}. The scripts and the results of the experiments are available from the author on reasonable request.

\textbf{Acknowledgments.} The author thanks the anonymous reviewers of an earlier version of this manuscript for their comments.

\appendix
\section{S-boxes of this work}\label{app:sboxes}

The S-boxes are given in hexadecimal, row $i$ and column $j$ giving $S(16i+j)$.

\paragraph{Algorithm~\ref{alg:hc}, run 1.} Coordinate nonlinearities 112, 112, 112, 112, 112, 112, 112, 112, $\NL(S)=94$, $\delta(S)=10$.
{\footnotesize\ttfamily\noindent
41 6d 2f ff 07 9b c9 a6 35 b2 31 fa c3 ae 70 25
\\f3 22 2b 7f 9f c4 78 c5 7e 71 f7 e9 da 30 49 32
\\36 76 77 de 3d bc 89 cb 13 ca 1c 59 9e 47 79 98
\\11 88 9d f9 26 ea ee c1 d9 fe 0c ba 0d 7b ef 5b
\\dd 52 e3 57 3c 65 3f 53 74 27 bb 14 15 a9 24 b1
\\60 90 c6 12 1f 9c 84 23 39 d6 09 56 0a 20 99 95
\\17 04 e6 a0 dc 1d 66 a8 4c b7 8f 94 93 69 45 2a
\\e5 a3 b0 2d e8 a7 86 68 bf be 46 d4 2e cf a5 0e
\\42 54 d3 62 eb e2 e0 5a 21 8b 4f c7 fd 33 03 df
\\b5 92 c8 bd 4e 6b f4 d0 7d 5e ec 85 29 1b 82 cc
\\9a 16 8c 5d 2c c0 6f 5f 7a 08 ac 64 b3 67 96 01
\\4d f0 ab 81 d2 80 b6 55 f8 0b d1 a1 4b 19 a4 8e
\\6a 50 48 3e f6 ce ad f1 58 3b 8d e1 34 e7 38 87
\\db b9 6c 37 d7 f2 02 8a 43 06 05 ed 51 1a 97 3a
\\fc b8 f5 72 aa 00 b4 fb af 6e 63 d5 e4 0f 7c 18
\\75 40 61 a2 4a 73 c2 28 5c 1e 10 83 cd d8 91 44

}

\paragraph{two-phase search, run 1.} Coordinate nonlinearities 112, 112, 112, 112, 112, 112, 112, 112, $\NL(S)=98$, $\delta(S)=10$.
{\footnotesize\ttfamily\noindent
5f e4 2f 0f 07 b9 c9 a6 35 b2 31 fa 93 ae 71 34
\\f9 22 2b 7f 9f c4 78 c5 7e 70 f7 e9 da 30 41 32
\\36 76 77 de 3d bc 89 cb 13 ca 1c 59 9e 47 79 98
\\11 88 9d f3 26 ea ee c1 d9 fe 0c ba 0d 7b ff 5b
\\dd 52 e3 57 3c 25 3f 53 74 27 bb 14 15 a9 24 b1
\\60 90 c6 12 1f 9c 84 23 39 d6 09 56 0a 20 99 95
\\17 04 e6 a0 dc 1d 66 a8 4c b7 8f 94 c3 69 45 2a
\\e5 a3 b0 2d e8 a7 86 68 bf be 46 d4 2e cf a5 0e
\\42 54 d3 62 eb e2 e0 5a 21 8b 4f c7 fd 33 03 df
\\b5 92 c8 bd 4e 6b f4 d0 7d 5e ec 85 29 1b 82 cc
\\9a 16 8c 5d 2c c0 ef 49 7a 08 ac 64 b3 67 96 01
\\4d f0 ab 81 d2 80 b6 55 f8 0b d1 a1 4b 19 a4 8e
\\6a 50 48 3e f6 ce ad f1 58 3b 8d e1 6d e7 38 87
\\db 9b 6c 37 d7 f2 02 8a 43 06 05 ed 51 1a 97 3a
\\fc b8 f5 72 aa 00 b4 fb af 6e 63 d5 65 6f 7c 18
\\75 40 61 a2 4a 73 c2 28 5c 1e 10 83 cd d8 91 44

}

\paragraph{Algorithm~\ref{alg:cbc}, run 51 (best of 100).} Coordinate nonlinearities 116, 116, 116, 116, 116, 116, 116, 114, $\NL(S)=96$, $\delta(S)=12$.
{\footnotesize\ttfamily\noindent
83 a0 41 78 db 4e c7 cd 80 32 91 bf 7e 25 76 dc
\\d3 20 5d 69 00 70 55 51 7c b3 65 71 cb f2 28 58
\\0d 23 56 3a 89 d0 fb 44 de fc 4b 08 2c 35 a6 4a
\\6a 4c 46 f5 13 49 a3 06 cf df 93 c1 c4 39 ee 68
\\e4 dd 6f e6 9e 3b 7b 1a 43 1c 27 bc ba c5 04 16
\\b7 96 c3 84 a2 8e 15 f0 8b 8f aa 57 d5 07 22 ed
\\5e fe 63 9a 3f 0b ea ae 38 6b 50 75 5f ce 64 62
\\c8 19 fa fd 99 92 2b 05 17 ca d4 ec 14 c6 1b 2a
\\ac c0 31 e1 61 f9 b9 f3 b6 24 26 d9 ad 4f 7f 60
\\3c 3e 79 7a a1 67 c9 29 2e 30 86 37 8d 77 a5 9d
\\e9 95 33 e2 0f 52 2f 6d 85 5b 45 b1 e0 98 9f e8
\\d1 5a 34 b5 72 ef 81 82 66 a4 c2 10 42 e7 ab 02
\\af 47 36 d8 f8 9b b4 3d 03 1d 97 73 9c a7 eb f6
\\5c bd 88 e5 b0 87 f7 2d f4 11 18 53 48 94 1e d7
\\0e b8 da 1f 74 59 54 d2 f1 a9 40 cc 6e bb ff b2
\\d6 01 21 4d 8a 6c 7d e3 a8 8c 0c 90 09 0a be 12

}


\begin{thebibliography}{99}
\bibitem{tang2005}
Tang G, Liao X, Chen Y (2005) A novel method for designing S-boxes based on chaotic maps. Chaos Solitons Fractals 23(2):413--419. \url{https://doi.org/10.1016/j.chaos.2004.04.023}

\bibitem{chen2004}
Chen G, Chen Y, Liao X (2007) An extended method for obtaining S-boxes based on three-dimensional chaotic Baker maps. Chaos Solitons Fractals 31(3):571--579. \url{https://doi.org/10.1016/j.chaos.2005.10.022}

\bibitem{dimitrov2020}
Dimitrov M (2020) On the design of chaos-based S-boxes. IEEE Access 8:117173--117181. \url{https://doi.org/10.1109/ACCESS.2020.3004526}

\bibitem{daemen1999}
Daemen J, Rijmen V (1999) AES proposal: Rijndael. In: First Advanced Encryption Standard (AES) Candidate Conference. NIST, Gaithersburg

\bibitem{duong2025}
Duong PP, Pham CK (2025) Constructing $8 \times 8$ S-boxes with optimal Boolean function nonlinearity. Cryptography 9(4):67. \url{https://doi.org/10.3390/cryptography9040067}

\bibitem{clark2000}
Clark JA, Jacob JL (2000) Two-stage optimisation in the design of Boolean functions. In: Information Security and Privacy (ACISP 2000). Lecture Notes in Computer Science, vol 1841. Springer, Berlin, Heidelberg, pp 242--254. \url{https://doi.org/10.1007/10718964_20}

\bibitem{clark2004}
Clark JA, Jacob JL, Stepney S (2004) Searching for cost functions. In: Proceedings of the 2004 Congress on Evolutionary Computation (CEC 2004). IEEE, pp 1517--1524. \url{https://doi.org/10.1109/CEC.2004.1331076}

\bibitem{kuznetsov2021}
Kuznetsov A, Poluyanenko N, Kandii S, Zaichenko Y, Prokopovich-Tkachenko D, Katkova T (2021) WHS cost function for generating S-boxes. In: 2021 IEEE 8th International Conference on Problems of Infocommunications, Science and Technology (PIC S\&T). IEEE, pp 434--438. \url{https://doi.org/10.1109/PICST54195.2021.9772133}

\bibitem{kuznetsov2024}
Kuznetsov O, Poluyanenko N, Frontoni E, Arnesano M, Smirnov O (2024) Evolutionary approach to S-box generation: optimizing nonlinear substitutions in symmetric ciphers. In: Problems of Infocommunications, Science and Technology (PICST 2024). CEUR Workshop Proceedings, vol 3829, pp 1--11. \url{https://ceur-ws.org/Vol-3829/paper1.pdf}

\bibitem{kuznetsov2024sbgen}
Kuznetsov A, Kandii S, Frontoni E, Poluyanenko N (2024) SBGen: a high-performance library for rapid generation of cryptographic S-boxes. SoftwareX 27:101788. \url{https://doi.org/10.1016/j.softx.2024.101788}

\bibitem{martinez2023}
Mart\'{i}nez-D\'{i}az I (2023) Ceibaco: REST API and single page application for the generation and evaluation of bijective S-boxes. arXiv preprint arXiv:2305.17798. \url{https://doi.org/10.48550/arXiv.2305.17798}

\bibitem{millan1998}
Millan W, Clark A, Dawson E (1998) Heuristic design of cryptographically strong balanced Boolean functions. In: Advances in Cryptology -- EUROCRYPT'98. Lecture Notes in Computer Science, vol 1403. Springer, Berlin, Heidelberg, pp 489--499. \url{https://doi.org/10.1007/BFb0054148}

\bibitem{picek2016cost}
Picek S, Cupic M, Rotim L (2016) A new cost function for evolution of S-boxes. Evol Comput 24(4):695--718. \url{https://doi.org/10.1162/EVCO_a_00191}

\bibitem{kuznetsov2022}
Kuznetsov A, Kandii S, Poluyanenko N, Frontoni E, Peliukh O (2022) Optimization of the PCF cost function for the generation of highly nonlinear S-boxes. In: 2022 IEEE 9th International Conference on Problems of Infocommunications, Science and Technology (PIC S\&T). IEEE, pp 470--474. \url{https://doi.org/10.1109/PICST57299.2022.10238674}

\bibitem{kuznetsov2024crypto}
Kuznetsov O, Poluyanenko N, Frontoni E, Kandiy S (2024) Enhancing smart communication security: a novel cost function for efficient S-box generation in symmetric key cryptography. Cryptography 8(2):17. \url{https://doi.org/10.3390/cryptography8020017}

\bibitem{kuznetsov2024electronics}
Kuznetsov O, Poluyanenko N, Frontoni E, Kandiy S, Karpinski M, Shevchuk R (2024) Enhancing cryptographic primitives through dynamic cost function optimization in heuristic search. Electronics 13(10):1825. \url{https://doi.org/10.3390/electronics13101825}

\bibitem{jassim2026}
Jassim SA, Zwiad AH, Al-Beder ZMS (2026) A chaotic-initiated discrete optimization framework for cryptographically strong AES S-box generation. Cybern Inf Technol 26(2):132--153. \url{https://doi.org/10.2478/cait-2026-0018}

\bibitem{ustun2026}
Ustun D, Sahinkaya S (2026) An application of ABC algorithm for 2D ZST map parameter optimization and S-box design in image encryption. Appl Soft Comput 199:115346. \url{https://doi.org/10.1016/j.asoc.2026.115346}

\bibitem{cassal2019}
Cassal-Quiroga BB, Campos-Cant\'{o}n E (2019) Generation of dynamical S-boxes via lag time chaotic series for cryptosystems. arXiv preprint arXiv:1902.06412. \url{https://doi.org/10.48550/arXiv.1902.06412}

\bibitem{lambic2020}
Lambi\'{c} D (2020) A new discrete-space chaotic map based on the multiplication of integer numbers and its application in S-box design. Nonlinear Dyn 100:699--711. \url{https://doi.org/10.1007/s11071-020-05503-y}

\bibitem{liu2018}
Liu L, Zhang Y, Wang X (2018) A novel method for constructing the S-box based on spatiotemporal chaotic dynamics. Appl Sci 8(12):2650. \url{https://doi.org/10.3390/app8122650}

\bibitem{alexan2025}
Alexan W, El Shabasy NH, Ehab N, Maher EA (2025) A secure and efficient image encryption scheme based on chaotic systems and nonlinear transformations. Sci Rep 15:31246. \url{https://doi.org/10.1038/s41598-025-15794-z}

\bibitem{ullah2025}
Ullah S, Liu X, Waheed A, Zhang S (2025) S-boxes on the combined dynamics of fractional-order chaotic systems and their application to provably secure image encryption. Multimed Tools Appl 84:44145--44181. \url{https://doi.org/10.1007/s11042-025-20882-3}

\bibitem{said2026}
Said L, Alshammari FS, Khan M (2026) Chaos-driven design of highly nonlinear S-boxes for secure and efficient lightweight image encryption. Sci Rep 16:30175. \url{https://doi.org/10.1038/s41598-026-58835-x}

\bibitem{razaq2017}
Razaq A, Yousaf A, Shuaib U, Siddiqui N, Ullah A, Waheed A (2017) A novel construction of substitution box involving coset diagram and a bijective map. Secur Commun Netw 2017:5101934. \url{https://doi.org/10.1155/2017/5101934}

\bibitem{zhu2023}
Zhu S, Deng X, Zhang W, Zhu C (2023) Secure image encryption scheme based on a new robust chaotic map and strong S-box. Math Comput Simul 207:322--346. \url{https://doi.org/10.1016/j.matcom.2022.12.025}

\bibitem{alali2024}
Alali AS, Ali R, Jamil MK, Ali J, Gulraiz (2024) Dynamic S-box construction using Mordell elliptic curves over Galois field and its applications in image encryption. Mathematics 12(4):587. \url{https://doi.org/10.3390/math12040587}

\bibitem{abbasi2025}
Abbasi AZ, Rafiq A, Jaghdam IH, Maatki C, Hassen W, Alshammari BM (2025) Generalized triangle group based S-box construction for secure image encryption. Sci Rep 15:38608. \url{https://doi.org/10.1038/s41598-025-22558-2}

\bibitem{jamal2025}
Jamal SS, Ali R, Jamil MK, Nooh SA, Alblehai F, Gulraiz (2025) Secure S-box construction with 1D chaotic maps and finite field theory for block cipher encryption. Alex Eng J 125:278--296. \url{https://doi.org/10.1016/j.aej.2025.03.109}

\bibitem{picek2015thesis}
Picek S (2015) Applications of evolutionary computation to cryptology. Dissertation, Radboud University Nijmegen and University of Zagreb

\bibitem{picek2014get}
Picek S, Batina L, Jakobovic D, Ege B, Golub M (2014) S-box, SET, match: a toolbox for S-box analysis. In: Information Security Theory and Practice (WISTP 2014). Lecture Notes in Computer Science, vol 8501. Springer, Berlin, Heidelberg, pp 140--149. \url{https://doi.org/10.1007/978-3-662-43826-8_10}

\bibitem{behera2021bsat}
Behera PK, Gangopadhyay S (2021) BSAT: a new tool for analyzing cryptographic strength of Boolean function and S-box of symmetric cryptosystem. In: Progress in Advanced Computing and Intelligent Engineering. Springer, Singapore, pp 557--569. \url{https://doi.org/10.1007/978-981-33-4299-6_46}

\bibitem{ozkaynak2020}
\"{O}zkaynak F (2020) An analysis and generation toolbox for chaotic substitution boxes: a case study based on chaotic labyrinth Rene Thomas system. Iran J Sci Technol Trans Electr Eng 44:89--98. \url{https://doi.org/10.1007/s40998-019-00230-6}

\bibitem{aydin2024}
Ayd\i n Y, \"{O}zkaynak F (2024) Automated chaos-driven S-box generation and analysis tool for enhanced cryptographic resilience. IEEE Access 12:312--328. \url{https://doi.org/10.1109/ACCESS.2023.3346319}

\bibitem{aydin2026}
Ayd\i n Y, \"{O}zkaynak F (2026) An integrated online platform for cryptographic analysis of substitution boxes and image encryption metrics. Signal Image Video Process 20:153. \url{https://doi.org/10.1007/s11760-026-05178-9}

\bibitem{martinez2024webapi}
Mart\'{i}nez-D\'{i}az I (2024) Web API for S-box evaluation. Preprint, ResearchGate. \url{https://doi.org/10.13140/RG.2.2.33925.77280}

\bibitem{wu2011npcr}
Wu Y, Noonan JP, Agaian S (2011) NPCR and UACI randomness tests for image encryption. Cyber Journals: Multidisciplinary Journals in Science and Technology, Journal of Selected Areas in Telecommunications (JSAT) April 2011:31--38
\end{thebibliography}
\end{document}